\documentclass[aps,pra,reprint,floatfix,longbibliography,superscriptaddress]{revtex4-2}
\usepackage{amsmath,amssymb,bm,graphicx,braket,xcolor,hyperref}

\newcommand{\bq}{\begin{equation}} \newcommand{\eq}{\end{equation}}
\newcommand{\bqali}{\bq\begin{aligned}}
\newcommand{\eqali}{\end{aligned}\eq}
\newcommand{\bqn}{\begin{equation*}}
\newcommand{\eqn}{\end{equation*}}

\newcommand\D{\operatorname{d}}
\renewcommand\k{{\bf k}}

\DeclareMathOperator{\diag}{diag}

\newcommand\p{{\bf p}}

\newcommand{\OO}{{\bm \Omega}}

\newcommand{\Tr}{\operatorname{Tr}}
\newcommand{\Frob}[1]{\left\|#1\right\|_{\mathrm F}}

\newcommand{\Pmat}{\mathsf P}
\newcommand{\nBE}{n_{\mathrm B}}
\newcommand\sinc{\operatorname{sinc}}
\newcommand\Var{\operatorname{Var}}
\hypersetup{colorlinks=true,citecolor=blue!65!black,linkcolor=blue!55!black,urlcolor=blue!55!black}

\begin{document}
\title{Blackbody photons resolve the orientation of a cubic quantum rotor}
\author{Hamid Reza Naeij}
\email[Corresponding author: ]{hnaeij@mail.uni-paderborn.de}
\affiliation{Institute for Photonic Quantum Systems (PhoQS) and Department of Computer Science,\\ Paderborn University, Germany}
\author{Mohammadreza Moeini}
\email{mmoeinifakhrdavood1@sheffield.ac.uk}
\affiliation{Physics and Astronomy, School of Mathematical and Physical Sciences,
University of Sheffield, Sheffield S3 7RH, United Kingdom}

\begin{abstract}
For a quantum rotor formed by a homogeneous, isotropic dielectric
cube, the electric-dipole polarizability is isotropic, so elastic dipole
scattering cannot distinguish its orientations. Beyond the
electric-dipole approximation, the cube's finite spatial extent makes
the scattering amplitude orientation dependent, allowing scattered
photons to acquire information about its orientation and thereby
suppress coherence between distinct orientations. We derive the resulting orientational decoherence rate in an isotropic blackbody field, using the first Born approximation to obtain an explicit angular dependence for arbitrary relative rotations. In the long-wavelength regime, the first orientation-dependent term in the cube form factor is quartic in the wave-vector transfer, giving a leading first-Born rate proportional to
$\chi_c^2 d_c^{14}T^{15}$, where $T$ is the blackbody bath
temperature, $\chi_c$ is the dielectric contrast, and $d_c$ is the
cube edge length. For rotation about a face normal, the rate is maximal at a relative angle of $\pi/4$ and vanishes exactly at a quarter-turn, which restores the cube. Fourfold symmetry restricts angular-momentum transfers about this axis to multiples of $4\hbar$; the leading long-wavelength contribution consists only of $\pm4\hbar$ jumps. We show how visibility decay at two angular separations, combined with angular-momentum variance growth, bounds the total rate of larger jumps. A small mismatch between the transverse edge lengths breaks the fourfold symmetry and produces a leading first-Born contribution proportional to $T^{11}$, which can be isolated through quarter-turn visibility decay. Finally, coupled-dipole calculations show that internal fields can substantially enhance the decoherence rate at finite dielectric contrast.
\end{abstract}
\maketitle

\section{Introduction}
\label{sec:intro}
The rotational motion of molecules and levitated nanoparticles provides a way to study quantum coherence and the exchange of angular momentum with the surrounding environment \cite{SchmidtLemeshko2015,SticklerHornbergerKim2021}.
Unlike translational motion, the orientation of a rigid body
belongs to a compact configuration space, giving rise to
distinctive quantum phenomena such as rotational interference,
revivals, and coherent superpositions of orientations
\cite{SticklerNanorotors,Schrinski2022}.
These distinctive quantum properties have stimulated growing interest in the coherent control and manipulation of rotational degrees of freedom.
Levitated nanorotors have demonstrated exceptionally sensitive
torque measurements \cite{Ahn2020}, while rotational states of
trapped molecules have been exploited for quantum-state encoding
and entanglement generation \cite{Bao2023}. Rotational degrees
of freedom also provide a basis for quantum error-correcting
codes designed to protect information against perturbations
of orientation and angular momentum \cite{Albert2020}.
Moreover, coherent superpositions of nanoparticle orientations
provide a promising route to rotational interferometry and
tests of quantum coherence in mesoscopic systems
\cite{Rusconi2022}.

Experimental advances have improved the control of rotational
motion through torsional optomechanics, optical driving, and
manipulation of levitated nanoparticles
\cite{Hoang,Kuhn1,Kuhn2,Zielinska}.
Recent demonstrations of near-ground-state cooling of
nanorotor librational modes \cite{Troyer2026} and
rotational decoherence in a trapped-ion planar rotor
\cite{Glikin} further highlight the importance of
understanding the mechanisms that limit rotational coherence.
Environmental scattering can suppress coherence between
distinct orientations by transferring orientational
information to the surrounding degrees of freedom
\cite{Joos,Zhong,Stickler}.
For dielectric ellipsoids in blackbody radiation at temperature $T$,
the electric-dipole approximation predicts a decoherence
rate proportional to $T^7$ for a frequency-independent,
anisotropic polarizability \cite{Zhong}.
Subsequent studies have extended the theory to
spatio-orientational decoherence \cite{Stickler},
perturbative scattering descriptions \cite{Carlesso},
angular-momentum diffusion \cite{CubePapendell2017},
and symmetry-protected rotational degrees of
freedom \cite{Pedernales}.
These developments highlight an important distinction:
the geometric anisotropy of a particle does not necessarily
imply an anisotropic electric-dipole response.

This distinction raises a fundamental question about the
information carried by scattered radiation. An isotropic
electric-dipole polarizability makes the Rayleigh scattering
response independent of the particle's orientation, even
when different orientations correspond to geometrically
distinct configurations. Consequently, the dipole
approximation predicts no scattering-induced orientational
decoherence, although the particle continues to scatter
photons. The absence of dipole-level distinguishability,
however, does not imply complete protection against
decoherence. At finite wavelengths, the scattered field
can resolve the spatial distribution of the dielectric
material and thereby acquire information about its
orientation. Determining the resulting decoherence
requires identifying the first orientation-dependent
contribution to the scattering amplitude and evaluating
its thermal average. The particle's discrete rotational symmetry also constrains the angular
momentum exchanged with the scattered photons. This raises two further
questions: what can orientational coherence measurements reveal about
the allowed transfer channels, and how do small departures from the
ideal geometry modify those channels?

These questions are also relevant to cubic particles, which have
attracted interest in quantum photonics. Cuboidal CsPbBr$_3$ quantum
dots have been investigated as single-photon emitters \cite{Mi2025};
optical trapping of a cube has been modeled theoretically
\cite{Branczyk2007}; and controlled three-dimensional rotation has been
demonstrated for birefringent cubic calcite microparticles
\cite{Wu2025}. These studies of the optical response and rotational
control of cubic particles provide a timely context for the questions
raised above. A homogeneous dielectric cube provides a simple setting
in which to address them.
The cube scatters light even in the electric-dipole limit, where its
scattering amplitude is independent of orientation. This makes it
possible to identify the finite-wavelength contribution that first
allows thermal photons to distinguish two orientations and to quantify
the resulting loss of rotational interference visibility.
Its fourfold symmetry about a face normal
restricts the allowed angular-momentum transfers about that axis, while
a small mismatch between the two transverse edge lengths lowers the
symmetry and permits additional transfers.

In this work, we study orientational decoherence and angular-momentum
transfer of a rigid dielectric cube interacting with isotropic blackbody
radiation through elastic photon scattering. We analyze the
orientation-dependent scattering in the first Born approximation,
including the effects of cubic symmetry and small transverse-edge
mismatches. We also relate visibility decay to angular-momentum
variance, assess the long-wavelength approximation using the full cube
form factor, and use coupled-dipole calculations to examine internal-field
effects at finite dielectric contrast.

The paper is organized as follows. Section \ref{sec:scattering} introduces the scattering
model, and Section \ref{sec:si} derives the electric-dipole decoherence rate and resolves the scattering amplitude into spherical harmonic channels.
Section \ref{sec:cubeSize} treats finite-size scattering by an ideal cube.
Section \ref{sec:cubeAngular} relates angular-momentum transfer to visibility decay, and
Section \ref{sec:transverse} examines the effect of unequal transverse edges.
Section \ref{sec:cube_numerical_range} tests the analytical predictions numerically and
Section \ref{sec:conclusion} summarizes the results.
\begin{figure}[t]
\centering
\includegraphics[width=1.02\linewidth]{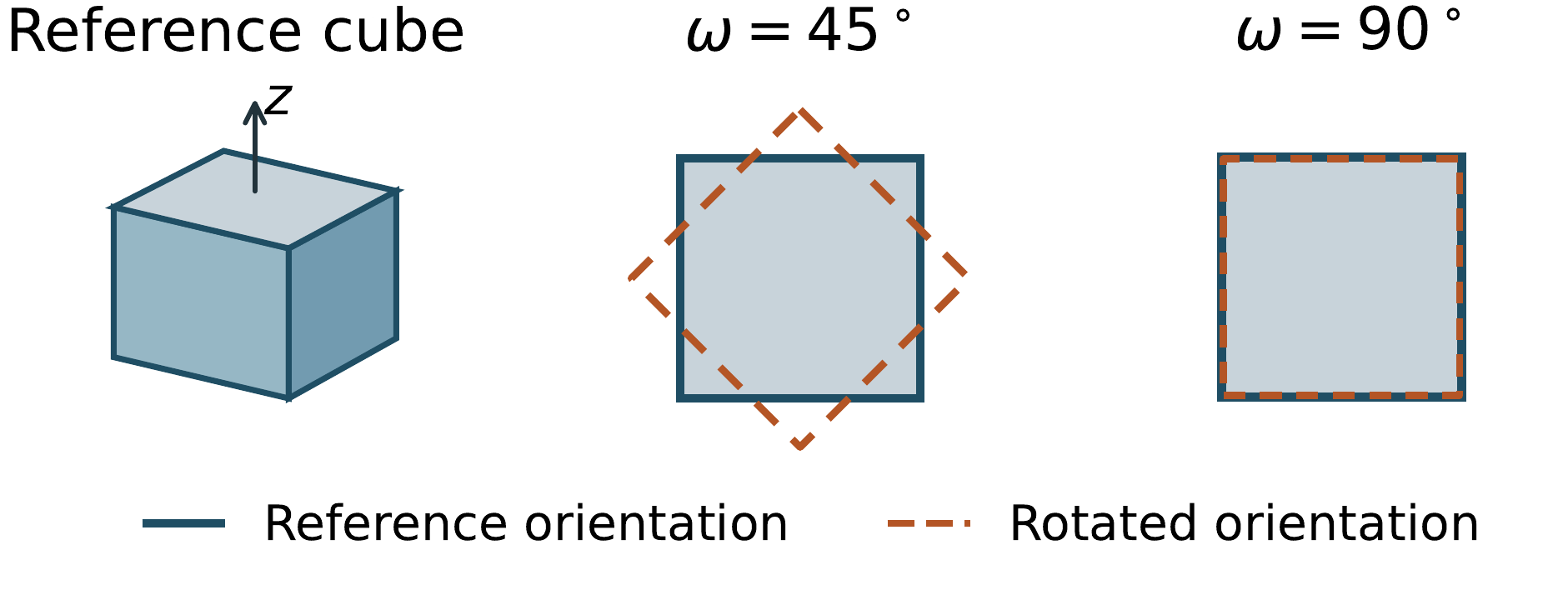}
\caption{
A homogeneous dielectric cube and two relative
orientations about the face-normal $z$ axis.
The middle and right panels show top views of the
reference (solid blue) and rotated (dashed red)
orientations. Within the electric-dipole approximation,
the isotropic polarizability yields zero orientational
decoherence for all relative angles.
At $\omega=45^\circ$, finite-wavelength scattering
can distinguish the two configurations and induce
decoherence. At $\omega=90^\circ$, the configurations
coincide, and cubic symmetry guarantees an exactly
vanishing elastic decoherence rate.
}
\label{fig:geometry}
\end{figure}

\section{Model}
\label{sec:scattering}
We consider a homogeneous dielectric cube of mass $M$
and edge length $d_c$, with its center of mass fixed
at the origin. Its orientation state is denoted by
$\ket{\OO}$, where $\OO=(\alpha,\beta,\gamma)$
specifies the three Euler angles.
We choose a reference orientation $\ket{\bm{0}}$
in which the edges of the cube are aligned with
the laboratory coordinate axes.
An arbitrary orientation is obtained through
$\ket{\OO}= \hat D_{\mathrm{S}}(\OO)\ket{\bm{0}}$,
where the rotation operator can be defined
\begin{equation}
\hat D_{\mathrm{S}}(\OO)
=e^{-i \hat L_z\gamma/\hbar}
 e^{-i \hat L_x\beta/\hbar}
 e^{-i \hat L_z\alpha/\hbar},
\end{equation}
where $ \hat L_i$ denotes the angular-momentum operator
along the $i$th axis \cite{Sakurai}. For rotation about the face-normal $z$ axis, we set $\beta=\gamma=0$
and denote the remaining Euler angle by $\phi=\alpha$. The two
orientations in Figure \ref{fig:geometry} then differ by
$\omega=\alpha-\alpha'$.

The cube is initially uncorrelated with a homogeneous,
isotropic environment. 
We treat successive scattering events as independent, so that each
incoming photon is uncorrelated with the rotor and with previously
scattered photons. During a single event, the scattering time is
short compared with the time over which the rotor changes its
orientation appreciably. This sudden approximation allows us to
evaluate the scattering amplitude at a fixed orientation in each
branch of the superposition. With the center of mass held fixed,
we also neglect the change in rotational kinetic energy when
evaluating the photon scattering. This recoil-free approximation
is valid when that energy change is small compared with the photon
energy and the resulting frequency shift has a
negligible effect on the amplitude. We therefore use the same
wave-number magnitude for the incident and outgoing photon,
while allowing angular momentum to be transferred to the rotor.

The general master equation for orientational coherence
and the corresponding rotational decoherence rate
were derived in our previous work \cite{Carlesso},
using an approach complementary to that of
 \cite{Zhong}. These results apply to the cubic
rotor under the stated assumptions, with its specific
geometry entering through the orientation-dependent
scattering amplitude.

For two orientations separated by
$\omega=\alpha-\alpha'$ about the laboratory $z$ axis, chosen
along a face normal of the reference cube,
elastic photon scattering suppresses the off-diagonal element
$\rho_{\mathrm S}(\alpha,\alpha',t)$ of the rotor density
matrix according to
\bq
\label{eq:master_equation}
\frac{\D \rho_\text{\tiny S}(\alpha,\alpha',t)}{\D t}=-\Lambda_R\rho_\text{\tiny S}(\alpha,\alpha',t).
\eq
The rotational decoherence rate is \cite{Carlesso}
\bqali
\label{expr5}
\Lambda_R
=n \int \D k\,v(k)\rho(k)\frac{1}{8\pi}
\int \D\hat\k'\int \D \hat\p'\bigl|\Delta f^\omega
(k\hat\k',k\hat\p')\bigr|^2,
\eqali
where the incident and outgoing wave vectors are $k\hat{\mathbf{k}}'$
and $k\hat{\mathbf{p}}'$, respectively. Elastic scattering
preserves their common magnitude $k$, and the angular integrals
run over their propagation directions. The environment contains $N_{\rm env}$ particles in a normalization
volume $V_{\rm env}$, giving a number density
$n=N_{\rm env}/V_{\rm env}$. Their radial wavenumber distribution is $\rho(k)=4\pi k^2\mu(k)$. Moreover, $v(k)$ is the environmental
particle velocity where $v(k)=c$ for photons in vacuum and $v(k)=\hbar k/m_E$ for nonrelativistic environmental particles of mass $m_E$. Furthermore, the scattering amplitude difference is
\bq
\label{eq:deltaf}
\Delta f^\omega(\k',\p')=f(\k',\p')-f(\k'_\omega,\p'_\omega),
\eq
where $\k'_\omega$ and $\p'_\omega$ are the two wave vectors rotated through $\omega$ about $z$. For photon scattering, we use the same laboratory-frame polarization
modes in both amplitudes, so that only the rotor orientation changes
between the two branches. 
Accounting for rotational friction requires
a kinetic treatment \cite{SticklerFriction}. 

\section{Orientational decoherence in the electric-dipole limit}
\label{sec:si}
In the electric-dipole approximation, the incident electric field is
treated as uniform across the rotor, and the scattered field is
determined by the induced electric dipole \cite{BohrenHuffman}.
The rotor's polarizability tensor relates this dipole moment to the
incident field. The loss of coherence between two orientations
therefore depends on the difference between their polarizability
tensors in the laboratory frame. We first derive the decoherence rate
in an isotropic blackbody field and express it in terms of the relative
orientation and the principal polarizabilities. We then resolve the
scattering amplitude into photon multipole modes to identify the
allowed angular-momentum transfers to the rotor.

\subsection{Blackbody scattering and the decoherence rate}
\label{subsec:dipole_rate}
For isotropic blackbody radiation at temperature $T$, the mean
occupation of a photon mode of wavenumber $k$ and the photon
number density per unit wavenumber are, respectively \cite{Loudon2000}
\begin{equation}
\label{eq:occupation}
\begin{split}
\nBE(k,T)
&=\frac{1}{\exp(\hbar ck/k_{\mathrm B}T)-1},\\
\frac{\mathrm d n_\gamma}{\mathrm dk}
&=\frac{k^2}{\pi^2}\nBE(k,T),
\end{split}
\end{equation}
where $k_{\mathrm B}$ is the Boltzmann constant. The factor $k^2/\pi^2$ is the density of photon modes per unit
volume and unit wavenumber, including both transverse polarizations.
Thus, $\D n_\gamma/\D k$ gives the blackbody counterpart of
$n\rho(k)$ in Eq. \eqref{expr5}.

For a photon propagating along $\hat{\mathbf n}$, the two transverse
polarization vectors span the plane perpendicular to $\hat{\mathbf n}$.
The projector onto this plane and its integral over all propagation
directions are given by \cite{Zhong}
\begin{equation}
\label{eq:projector}
\begin{split}
&\hat \Pmat(\hat{\mathbf n})
=\hat {\mathbb I}-\hat{\mathbf n}\hat{\mathbf n}^{\mathsf T},\\
&\int\mathrm d^2\hat{\mathbf n}\hat \Pmat(\hat{\mathbf n})
=\frac{8\pi}{3}\hat{\mathbb I}.
\end{split}
\end{equation}
By isotropy, the angular integral is proportional to the identity,
and its coefficient follows from $\Tr \hat \Pmat(\hat{\mathbf n})=2$.

Let $\mathbf{A}_{\boldsymbol{\Omega}\boldsymbol{\Omega}'}
= \boldsymbol{\alpha}_{\boldsymbol{\Omega}}
- \boldsymbol{\alpha}_{\boldsymbol{\Omega}'}$ denote the difference
between the two laboratory-frame polarizability tensors in SI units.
For propagation directions $\hat{\mathbf n}$ and $\hat{\mathbf n}'$,
let $\mathbf e_s(\hat{\mathbf n})$ and
$\mathbf e_{s'}(\hat{\mathbf n}')$ denote the incident and outgoing
transverse unit polarization vectors, respectively. For these fixed
photon modes, the electric-dipole scattering amplitude
gives the following difference between the two rotor orientations \cite{Zhong}
\begin{equation}
\label{eq:vector_f}
\Delta f_{s's}(\hat{\mathbf n}',\hat{\mathbf n};k)
= \frac{k^2}{4\epsilon_0\pi}\,
  \mathbf e_{s'}^{*}(\hat{\mathbf n}') \cdot
\mathbf{A}_{\boldsymbol{\Omega}\boldsymbol{\Omega}'}
  \mathbf e_s(\hat{\mathbf n}).
\end{equation}
Here $\epsilon_0$ is the vacuum permittivity, and the asterisk
denotes complex conjugation of the outgoing polarization vector.
For brevity, set $\mathbf A=\mathbf A_{\boldsymbol{\Omega}\boldsymbol{\Omega}'}$. Using
$\sum_s \mathbf e_s(\hat{\mathbf n})
\mathbf e_s^\dagger(\hat{\mathbf n})=\hat \Pmat(\hat{\mathbf n})$
and $\int \D^2\hat{\mathbf n}\,\hat \Pmat(\hat{\mathbf n})
=8\pi\mathbb I/3$, the angular and polarization average,
including the factor $1/2$ for unpolarized incident photons,
gives

\begin{equation}
\label{eq:cross}
\frac{1}{4\pi}\int\mathrm d^2\hat{\mathbf n}\,
   \frac{1}{2}\sum_s
   \int\mathrm d^2\hat{\mathbf n}'\sum_{s'}
   \left|\Delta f_{s's}\right|^2  = \frac{k^4}{18\pi\varepsilon_0^2}
   \Frob{\mathbf A}^2.
\end{equation}
where $\Frob{\mathbf A}
=\sqrt{\Tr(\mathbf A^\dagger\mathbf A)}=(\sum_{i,j}|A_{ij}|^{2})^{1/2}$ is the Frobenius norm
of the polarizability difference tensor.
Eq. \eqref{expr5} contributes a further factor of $1/2$ when
converting the averaged squared amplitude difference in Eq. \eqref{eq:cross}
into the decoherence rate.

Substituting the blackbody photon density from Eq. \eqref{eq:occupation} and the
averaged squared-amplitude difference from Eq. \eqref{eq:cross} into the
decoherence kernel in Eq. \eqref{expr5} gives
\bqali
\label{eq:si_general}
\Lambda_R(\OO,\OO';T)&=\frac{c}{36\pi^3\varepsilon_0^2}
\int_0^\infty\mathrm dk\,k^6\nBE(k,T)\\
&\times\Frob{\bm\alpha_\OO(k)
-\bm\alpha_{\OO'}(k)}^2.
\eqali
The rate vanishes when the two orientations
have identical laboratory-frame polarizability tensors at all
thermally populated wavenumbers, since the scattered photons then
carry no information that distinguishes the orientations. For the ideal cube, a homogeneous cube made of an optically isotropic
dielectric, cubic symmetry makes the electric-dipole polarizability
isotropic, so this rate vanishes for every pair of orientations.

We define the thermal wavenumber $k_T=k_{\mathrm B}T/(\hbar c)$.
For a real, frequency-independent polarizability, substituting
$y=k/k_T$ into Eq. \eqref{eq:si_general} and using
$\int_0^\infty \D y\,y^6/(e^y-1)=6!\,\zeta(7)$, where $\zeta$
is the Riemann zeta function, gives
\begin{equation}
\label{eq:tensor_kernel}
\begin{aligned}
\Lambda_R(\OO,\OO';T)
&= \mathcal C_7(T)\,
   \Frob{\bm\alpha_{\OO}-\bm\alpha_{\OO'}}^2,\\
\mathcal C_7(T)
&= \frac{6!\,\zeta(7)c}{36\pi^3\varepsilon_0^2}\,k_T^7.
\end{aligned}
\end{equation}
A complementary scattering approach yields the same $T^7$ dependence
for the orientational decoherence rate of a dielectric
ellipsoid \cite{Zhong}.

The nondispersive dipole rate has a spectral weight proportional to
$k^6 n_B(k,T)$, which peaks near $k=6k_T$. The electric-dipole
approximation requires both $ka_{\max}\ll 1$ and
$ka_{\max}|\sqrt{\varepsilon_r}|\ll 1$ over the wavenumbers that
contribute appreciably to the rate, where $a_{\max}$ is the largest edge length $a_{\max}=d_c$ for the
cube, and $\varepsilon_r$ is the relative permittivity of the
dielectric at the photon frequency \cite{BohrenHuffman}. If the polarizability varies
appreciably over this range, its frequency dependence must be retained
in Eq. \eqref{eq:si_general}. Absorption and thermal emission can provide
additional decoherence channels. Thermal emission depends on the
particle's internal temperature, which can differ from the bath
temperature \cite{SchaeferEmission}.

Let $\bm\alpha_0=\diag(\alpha_x,\alpha_y,\alpha_z)$
be the polarizability tensor in its principal-axis frame, and let
$R$ denote the relative rotation matrix expressed in the
principal-axis frame of the first orientation. Orthogonality of $R$ gives
\begin{equation}
\label{eq:polarizability}
\Frob{\bm\alpha_0-R\bm\alpha_0R^T}^2
=\sum_{i,j\in\{x,y,z\}}(\alpha_i-\alpha_j)^2R_{ij}^2.
\end{equation}
For a rotation through $\omega$ about the principal $z$ axis, this
yields 
\begin{equation}
\label{eq:Gamma}
\Lambda_R(\omega;T)=\Gamma_2(T)\sin^2\omega,
\end{equation}
where $\Gamma_2(T)=2\mathcal C_7(T)(\alpha_x-\alpha_y)^2$.
For the ideal cube, cubic symmetry enforces
$\alpha_x=\alpha_y=\alpha_z$, so the electric-dipole decoherence
rate vanishes for every relative orientation.

We now resolve the dipole scattering amplitude into spherical-harmonic
channels to identify the allowed angular-momentum transfers to the rotor.

\subsection{Spherical-harmonic channel analysis}
\label{sec:partials}
To identify the angular-momentum channels involved in Rayleigh scattering,
we express the dipole amplitude in a basis of transverse photon modes,
using the normalization of Eq. \eqref{eq:cross}. For a photon propagating
along $\hat{\mathbf n}$, the three direction cosines
$n_i=\hat{\mathbf n}\cdot\mathbf e_i$, with $i=x,y,z$, form a real basis
for the scalar spherical harmonics of degree one and $\mathbf e_i$ is a Cartesian unit vector. Their gradients on the
unit sphere are perpendicular to $\hat{\mathbf n}$ and, after normalization,
give the three orthonormal electric dipole modes
\begin{equation}
\mathbf g_i(\hat{\mathbf n})
=\sqrt{3/(8\pi)}\,\nabla_{S^2} n_i
=\sqrt{3/(8\pi)}\,\hat \Pmat(\hat{\mathbf n})\mathbf e_i.
\end{equation} 
Since $\hat \Pmat^T \hat \Pmat=\hat \Pmat$, Eq. \eqref{eq:projector} gives
$\int_{S^2} \D^2\hat{\mathbf n}\,
\mathbf g_i(\hat{\mathbf n}).  \mathbf g_j(\hat{\mathbf n})
=\delta_{ij}$, so the three electric dipole modes are orthonormal
under integration over photon directions. For a single rotor orientation $\boldsymbol{\Omega}$, the Rayleigh
scattering amplitude underlying Eq. \eqref{eq:vector_f} can be written
as an integral kernel on the space of transverse angular fields
\begin{equation}
f_{\OO}(\hat{\mathbf n}',\hat{\mathbf n};k)
=\frac{2k^2}{3\varepsilon_0}\sum_{ij}
\mathbf g_i(\hat{\mathbf n}')(\bm\alpha_{\OO})_{ij}
\mathbf g_j^\dagger(\hat{\mathbf n}),
\label{eq:mode}
\end{equation}
where $(\alpha_{\boldsymbol{\Omega}})_{ij}$ couples the incoming
Cartesian dipole mode $\mathbf g_j$ to the outgoing mode
$\mathbf g_i$, with $i,j\in\{x,y,z\}$.

In the Hilbert space of transverse angular fields, let
$\hat{\Pi}_\ell$ denote the projector onto photon modes with total
angular momentum quantum number $\ell$. The block
$\hat f_{\ell\ell'}=\hat \Pi_\ell \hat f\hat \Pi_{\ell'}$ describes scattering from an
incoming multipole of order $\ell'$ into an outgoing multipole of
order $\ell$. Consider two rotor orientations separated by a
rotation through $\omega$ about the $z$ axis. At fixed wavenumber $k$,
write $\Delta \hat f=\hat f(0)-\hat f(\omega)$. Averaging over the isotropic,
unpolarized incident photons and summing over all outgoing modes gives
a rate proportional to $\Tr(\Delta \hat f^\dagger\Delta \hat f)$.
Since the multipole projectors are complete and mutually orthogonal,
this trace separates into
\begin{equation}
\Tr(\Delta \hat f^\dagger\Delta \hat f)
=
\sum_{\ell,\ell'}
\Tr \left(\Delta \hat f_{\ell\ell'}^\dagger
\Delta \hat f_{\ell\ell'}\right),
\quad
\Delta \hat f_{\ell\ell'}=\hat \Pi_\ell\Delta \hat f\hat \Pi_{\ell'}.
\end{equation}
Thus each pair $(\ell,\ell')$ contributes a nonnegative rate
$\Lambda_{\ell\ell'}$, and thermal averaging gives
$\Lambda_R=\sum_{\ell,\ell'}\Lambda_{\ell\ell'}$.
Within each channel, the squared amplitude difference contains an
overlap between the scattering amplitudes for the two rotor
orientations. We define its normalized real part as
\begin{equation}
\mathcal I_{\ell\ell'}(\omega)
=\frac{1}{4}\Re\Tr \left[
\hat f^\dagger_{\ell\ell'}(0) \hat f_{\ell\ell'}(\omega)\right],
\end{equation}
where the trace runs over the incoming angular modes of order $\ell'$
and the factor $1/4$ fixes the normalization convention. 

We evaluate the overlap $\mathcal I_{\ell\ell'}(\omega)$ for arbitrary
outgoing and incoming multipole orders $\ell$ and $\ell'$. This requires
projecting the amplitude in Eq. \eqref{eq:mode} onto each pair of
multipole subspaces. Each Cartesian mode $\mathbf g_i$ belongs to the electric-dipole
subspace, which has total angular momentum quantum number $\ell=1$.
The projector $\hat \Pi_1$ therefore leaves $\mathbf g_i$ unchanged, while
$\hat \Pi_\ell$ with $\ell\ne 1$ maps it to zero. Hence
$\hat \Pi_\ell\mathbf g_i=\delta_{\ell 1}\mathbf g_i$.
Projecting the outgoing and incoming modes in Eq. \eqref{eq:mode} with
$\hat \Pi_\ell$ and $\hat \Pi_{\ell'}$, respectively, gives
\begin{equation}
\hat f_{\ell\ell'}(\Omega)
=\frac{2k^2}{3\varepsilon_0}
  \sum_{i,j}(\hat \Pi_\ell\mathbf g_i)
  (\bm\alpha_\Omega)_{ij}
  (\hat \Pi_{\ell'}\mathbf g_j)^\dagger
=\delta_{\ell 1}\delta_{\ell'1}\,\hat f(\Omega).
\end{equation}
Substituting these projected amplitudes into the overlap and using
the orthonormality of the $\mathbf g_i$, we obtain, for a rotation
through $\omega$ about the principal $z$ axis
\begin{align}
\mathcal I_{\ell\ell'}(\omega)
&=\delta_{\ell 1}\delta_{\ell'1}
  \frac{k^4}{9\varepsilon_0^2}
  \Tr(\bm\alpha_0\bm\alpha_\omega)
  \nonumber\\
&=\delta_{\ell 1}\delta_{\ell'1}
  \frac{k^4}{9\varepsilon_0^2}
  \left[
    \sum_{i=x,y,z}\alpha_i^2
    -(\alpha_x-\alpha_y)^2\sin^2\omega
  \right].
\end{align}
Thus $\mathcal I_{\ell\ell'}(\omega)$ vanishes for every pair with
$\ell\ne1$ or $\ell'\ne1$, at every relative orientation.

For each pair $(\ell,\ell')$, the decoherence cross section is
$\|\Delta \hat f_{\ell\ell'}\|_{\rm HS}^2/(16\pi)$, where Hilbert–Schmidt norm is
$\|\hat X\|_{\rm HS}^2=\Tr (\hat X^\dagger \hat X)$. The prefactor
combines the average over incident directions and polarizations with
the factor $1/2$ in the decoherence kernel. Since rotation preserves
the norm of each block, expanding the squared difference and
integrating over the blackbody photon flux gives
\begin{equation}
\Lambda_{\ell\ell'}(\omega;T)
=c\int_0^\infty \D k\,\frac{\D n_\gamma}{\D k}\,
\frac{\mathcal I_{\ell\ell'}(0)-\mathcal I_{\ell\ell'}(\omega)}
     {2\pi}.
\end{equation}
Only the difference $\mathcal I_{11}(0)-\mathcal I_{11}(\omega)$
survives in the channel sum. Its orientation-independent term cancels,
leaving a contribution proportional to
$(\alpha_x-\alpha_y)^2\sin^2\omega$. Thermal integration therefore
gives the rate for every channel
\begin{equation}
\Lambda_{\ell\ell'}(\omega;T)
=\delta_{\ell 1}\delta_{\ell'1}\,\Gamma_2(T)\sin^2\omega.
\end{equation}
Summing over $\ell$ and $\ell'$ recovers
$\Lambda_R(\omega;T)=\Lambda_{11}(\omega;T)=\Gamma_2(T)\sin^2\omega$,
in agreement with Eq. \eqref{eq:Gamma}.
Within the dipole channel, the rotor acquires the difference between
the incident and outgoing photon angular-momentum projections along
$z$. For $\alpha_x\ne\alpha_y$, the $\cos 2\phi$ and $\sin 2\phi$
components of the transverse polarizability give rise to jumps of
$+2\hbar$ and $-2\hbar$, each at rate
$\Gamma_2(T)/4$ \cite{CubePapendell2017}. The resulting variance
growth, $\partial_t\Var(\hat L_z)=2\hbar^2\Gamma_2(T)$,
provides the dipole reference for the fourfold angular-momentum
transfer of the cubic rotor.

Within the electric-dipole block, the incoming and outgoing photon
modes both have total angular-momentum quantum number $\ell=1$. Their
angular-momentum projection along the principal $z$ axis is
$m_\gamma\hbar$, where $m_\gamma\in\{-1,0,+1\}$. A rotation about $z$
leaves the $m_\gamma=0$ dipole mode unchanged. In the circular basis of
the $m_\gamma=\pm1$ modes, the
transverse polarizability has diagonal elements $(\alpha_x+\alpha_y)/2$.
For a rotor orientation angle $\phi$ about $z$, the two off-diagonal
elements are $(\alpha_x-\alpha_y)e^{\pm 2i\phi}/2$ and connect modes
whose projections differ by $2\hbar$.
When the scattering amplitudes for two orientations $\phi$ and $\phi'$
are subtracted, the orientation-independent diagonal terms cancel.
Writing $\omega=\phi-\phi'$, the squared difference of the phase
factors in either off-diagonal element is
$|e^{\pm 2i\phi}-e^{\pm 2i\phi'}|^2=4\sin^2\omega$.
A half-turn therefore leaves the dipole amplitude unchanged, and a
quarter-turn gives the maximum decoherence rate when
$\alpha_x\ne\alpha_y$.

We next examine how finite-wavelength scattering distinguishes
inequivalent orientations of the cube and how the cube's fourfold
symmetry appears in the angular dependence of the decoherence rate.

\section{Finite-size decoherence of a dielectric cube}
\label{sec:cubeSize}
In the electric-dipole approximation, a dielectric cube with isotropic
polarizability scatters light identically in every orientation.
Finite-size effects arise because light scattered from different
points within the cube accumulates different propagation phases.
The resulting interference can therefore distinguish orientations
that have the same dipole response. Here we identify the first
orientation-dependent term in the long-wavelength expansion of the
first-Born scattering amplitude and determine how the corresponding
decoherence rate depends on the cube's edge length, the blackbody
temperature, and the relative orientation.

We consider a homogeneous dielectric cube of edge length $d_{\rm c}$
with its center fixed at the origin. The material has real, isotropic
relative permittivity $\varepsilon_r$ and relative permeability
$\mu_r=1$. 
We denote its dielectric contrast relative to vacuum by
$\chi_{\rm c}=\varepsilon_r-1$.
At position $\mathbf r$ measured from the cube's center, the induced
polarization density inside the cube is
$\mathbf P(\mathbf r)=\varepsilon_0\chi_{\rm c}\mathbf E(\mathbf r)$,
where $\mathbf E(\mathbf r)$ is the total electric field at that point. In the first
Born approximation \cite{Yurkin2013,BohrenHuffman}, the incident field alone
drives the polarization. For an incident plane wave, this gives
\begin{equation}
  \mathbf P^{\rm B}(\mathbf r)
  = \varepsilon_0\chi_{\rm c}\mathbf E_{\rm inc}(\mathbf r)
  = \varepsilon_0\chi_{\rm c}E_0\,\mathbf e_s(\hat{\mathbf n})\,
    e^{ik\hat{\mathbf n}\cdot\mathbf r},
\end{equation}
where $E_0$ is the incident field amplitude. Each volume element
therefore radiates with the phase of the incident wave at its
position. Summing these contributions with their propagation phases
gives the cube form factor below. The resulting scattering amplitude
is linear in $\chi_{\rm c}$, so its contribution to the decoherence
rate is proportional to $\chi_{\rm c}^2$. 
To identify the leading orientation-dependent term, we consider the
low-temperature regime $d_{\rm c}k_T\ll1$, where
$k_T=k_B T/(\hbar c)$ is the thermal wavenumber.

Let $\mathbf q=k(\hat{\mathbf n}'-\hat{\mathbf n})$
denote the difference between the outgoing and incident photon wave
vectors. The normalized cube form factor $F_{\rm c}(\mathbf q)$ is the
volume average of $e^{-i\mathbf q\cdot\mathbf r}$ over the cube. In the
reference orientation, the edges lie along the coordinate axes, so
this average factors into three one-dimensional
integrals \cite{CubeNayuk2012}. Writing $f^{\rm B}_{s's}$ for the first
Born scattering amplitude from incident polarization $s$ to outgoing
polarization $s'$, we obtain
\begin{align}
&F_{\rm c}(\mathbf q)=\prod_{i=x,y,z}
 \sinc (d_{\rm c}q_i/2)\nonumber,\\
& f^{\rm B}_{s's}=\frac{k^2\chi_{\rm c} d_{\rm c}^3}{4\pi}
 (\mathbf e_{s'}^* \cdot\mathbf e_s) F_{\rm c}(\mathbf q),
 \label{eq:cubeBorn}
\end{align}
where $\sinc x=\sin x/x$. For relative rotation $R$, the
second branch samples $F_{\rm c}(R^T\mathbf q)$ with the same incident
and outgoing polarizations.

Let $q=|\mathbf q|$ and $\mathbf u=\mathbf q/q$ denote the magnitude
and direction of the wave-vector transfer, respectively. Define
$H_{\rm c}(\mathbf u)=\sum_{i=x,y,z}u_i^4$, where $u_i$ are the
components of $\mathbf u$ along the cube's reference axes. For
$qd_{\rm c}\ll 1$, expanding the logarithm of the form factor in
Eq. \eqref{eq:cubeBorn} gives
\begin{align}
 \log F_{\rm c}(\mathbf q)
 ={}&-\frac{d_{\rm c}^2q^2}{24}
 -\frac{d_{\rm c}^4q^4}{2880}H_{\rm c}(\mathbf u)
 +O((d_{\rm c}q)^6).
 \label{eq:cubeLog}
\end{align}
The quadratic term depends only on $q$ and is therefore
unchanged by rotation. Exponentiating also produces the isotropic
quartic term $d_{\rm c}^4q^4/1152$. Both terms cancel when we
subtract the form factors for the reference and rotated orientations,
leaving
\begin{align}
 \Delta F_{\rm c}={}&-\frac{d_{\rm c}^4q^4}{2880}
 [H_{\rm c}(\mathbf u)-H_{\rm c}(R^T\mathbf u)]
 +O((d_{\rm c}q)^6).
 \label{eq:cubeDiff}
\end{align}
Since $q$ is proportional to $k$ at fixed scattering angle,
Eqs. \eqref{eq:cubeBorn} and \eqref{eq:cubeDiff} give a leading orientation-dependent contribution
to the scattering amplitude of order $\chi_{\rm c}d_{\rm c}^7k^6$.

Let $v=\hat{\mathbf n}\cdot\hat{\mathbf n}'$ be the cosine of the
scattering angle. Since $\mathbf q=k(\hat{\mathbf n}'-\hat{\mathbf n})$,
we have $q^2=2k^2(1-v)$. At fixed $v<1$, the angular average over
incident and outgoing direction pairs is invariant under a common
rotation, so the direction $\mathbf u=\mathbf q/q$ is uniformly
distributed on the sphere. To express the dependence on the relative
rotation $R$, we introduce the dimensionless factor
\begin{equation}
 {\cal G}_{\rm c}(R)=3-\sum_{i,j=x,y,z}R_{ij}^4.
 \label{eq:cubeGeom}
\end{equation}
For unit vectors $\mathbf a$ and $\mathbf b$ with
$h=\mathbf a\cdot\mathbf b$, the average over a uniformly distributed
direction $\mathbf u$ is
\begin{equation}
\bigl\langle(\mathbf a\cdot\mathbf u)^4(\mathbf b\cdot\mathbf u)^4\bigr\rangle_{\mathbf u}
=\frac{9+72h^2+24h^4}{945}.
\end{equation}
This follows from the isotropic eighth moment of $\mathbf u$ by
summing over all pairings of its Cartesian indices and dividing by
$9!!=945$. For the axes $\mathbf e_i$ of the reference cube and
$R\mathbf e_j$ of the rotated cube, the scalar product is
$h=\mathbf e_i\cdot R\mathbf e_j=R_{ij}$. Expanding the squared
difference, summing over $i,j$, and using $\sum_{i,j}R_{ij}^2=3$
gives
\begin{equation}
 \left\langle[H_{\rm c}(\mathbf u)-H_{\rm c}(R^T\mathbf u)]^2
 \right\rangle=\frac{16}{315}{\cal G}_{\rm c}(R).
 \label{eq:cubeMoment}
\end{equation}
Since each row of $R$ has unit norm, $\sum_j R_{ij}^4\leq 1$, with
equality only when one entry is $\pm1$ and the others vanish. Thus
$\mathcal G_{\rm c}(R)=0$ precisely when $R$ is a signed permutation
matrix. Those with $\det R=1$ are the 24 proper rotations of the cube.
Each such rotation leaves the full form factor in Eq. \eqref{eq:cubeBorn} unchanged
at every wavelength. The same symmetry holds beyond the first Born
approximation: the rotated cube has the same dielectric profile and
therefore the same electromagnetic scattering amplitude. Hence the
elastic decoherence rate vanishes exactly for these relative rotations.

Let $\Lambda_{\rm c}^{\rm B}$ denote the elastic decoherence rate
obtained from the first Born amplitude in Eq. \eqref{eq:cubeBorn}. We use the blackbody photon number density in
Eq. \eqref{eq:occupation} and the factor of $1/2$ from the decoherence kernel in
Eq. \eqref{expr5}. At fixed scattering cosine $v$, averaging over the incident
polarizations and summing over the outgoing polarizations gives
$(1+v^2)/2$. The outgoing azimuthal integral contributes a factor
of $2\pi$, leaving the isotropic average over the direction
$\mathbf u$ of the wave-vector transfer. We obtain
\begin{align}
 \Lambda_{\rm c}^{\rm B}(R;T)
 ={}&\frac{c\chi_{\rm c}^2d_{\rm c}^6}{16\pi^3}
 \int_0^\infty \D k\, k^6 n_B(k,T)\nonumber\\
 &\times\int_{-1}^1 \D v\,\frac{1+v^2}{2}
 \left\langle|\Delta F_{\rm c}|^2\right\rangle_{\mathbf u},
 \label{eq:cubeIntegral}
\end{align}
where $c$ is the speed of light in vacuum. This expression retains the full sinc form factor of Eq. \eqref{eq:cubeBorn}.
To obtain the leading term for $d_{\rm c}k_T\ll 1$, we insert the
quartic form-factor difference from Eq. \eqref{eq:cubeDiff} and use the isotropic
average in Eq. \eqref{eq:cubeMoment}. Since $q^2=2k^2(1-v)$, the scattering-angle
integral is
\begin{equation}
\int_{-1}^{1} \D v\,\frac{1+v^2}{2}\,[2(1-v)]^4
=\frac{8192}{105}.
\end{equation}
The factor $q^8$ from the squared form-factor difference in Eq. \eqref{eq:cubeDiff} combines
with $k^6$ in Eq. \eqref{eq:cubeIntegral} to give the thermal moment
\begin{equation}
\int_0^\infty \D k\,k^{14}n_B(k,T)
=14!\,\zeta(15)\,k_T^{15}.
\end{equation}
Combining these results gives the rate scale
\begin{equation}
\label{eq:cubeThermal}
\Gamma_c(T)\simeq
\frac{585728\,\zeta(15)}{225\pi^3}\,
c\chi_c^2 d_c^{14}k_T^{15},
\end{equation}
and the orientation-dependent rate
\begin{equation}
\label{eq:orientation}
\Lambda_{\rm c}^{\rm B}(R;T)
=\Gamma_{\rm c}(T)\,\mathcal G_{\rm c}(R)
+O \left(\Gamma_{\rm c}(T)(d_{\rm c}k_T)^2\right).
\end{equation}
Eq. \eqref{eq:cubeThermal} shows how thermal photons distinguish
inequivalent orientations of the cube. At long wavelengths, the leading
scattering amplitude depends only on the cube's volume and dielectric
contrast, and the quadratic finite-size correction is also independent
of orientation. The first orientation-dependent term is quartic in
$q d_{\rm c}$ and reflects the directions of the cube's edges. At fixed
scattering angle, this term contributes four additional powers of $k$
to the amplitude difference and eight to its squared modulus. The
thermal spectral weight is therefore proportional to $k^{14}n_B(k,T)$
and peaks near $k=14k_T$. As the temperature rises, photons with
shorter wavelengths contribute more strongly because their scattering
is more sensitive to the edge directions. Thermal averaging gives the
$T^{15}$ dependence in Eq. \eqref{eq:cubeThermal}, with
$c d_{\rm c}^{14}k_T^{15}$ having units of inverse time.

Eqs. \eqref{eq:cubeThermal} and \eqref{eq:orientation} give the leading long-wavelength contribution
within the first Born approximation, which retains only the term
proportional to $\chi_c^2$ in the rate. They do not establish the
low-temperature asymptote at fixed, finite dielectric contrast. At
higher orders in $\chi_c$, internal fields can generate
orientation-dependent scattering amplitudes with lower powers of $k$,
which may dominate as $T$ decreases. The coupled-dipole results in
Section \ref{sec:cube_numerical_range} provide evidence that these corrections can be important for
the contrasts considered here, but the present calculation does not
derive their asymptotic powers or coefficients.

\section{Fourfold angular-momentum transfer and visibility decay}
\label{sec:cubeAngular}
A cubic rotor has fourfold rotational symmetry ($C_4$) about an axis
through the centers of two opposite faces, so a rotation through $\pi/2$
about this axis restores its original configuration. We examine how fourfold symmetry constrains the angular momentum
exchanged with scattered photons and how the allowed transfers affect
orientational coherence. For two narrow wave packets held at a fixed
angular separation, the visibility is determined by the amplitude
of the phase-dependent interference signal relative to its mean upon
recombination. Its decay rate depends on both the packet separation
and the angular momentum transferred in each scattering event.
We show how visibility-decay rates at selected separations, together
with the growth of the angular-momentum variance, bound the combined
rate of transfers beyond the leading channel.

Let $\phi$ and $\phi'$ denote the centers of two narrow orientational
wave packets held at a fixed angular separation $\omega=\phi-\phi'$
about the face-normal $z$ axis. Eq. \eqref{eq:cubeGeom} then gives
$\mathcal G_{\rm c}(R_z(\omega))=\sin^2(2\omega)$, so the leading
long-wavelength visibility-decay rate in the first Born approximation
is $\Gamma_{\rm c}(T)\sin^2(2\omega)$. It reaches its maximum at
$\omega=\pi/4$, where the two orientations are geometrically
inequivalent. At $\omega=\pi/2$, the $C_4$ symmetry of the cube
makes the elastic scattering amplitudes identical, so the elastic
decoherence rate vanishes exactly.

To relate the angular dependence of visibility decay to changes in
angular momentum about the fixed face-normal axis, we express the
scattering generator in terms of the Lindblad dissipator
$\mathcal D[\hat U]\hat \rho=\hat U \hat \rho \hat U^\dagger-\tfrac12\{\hat U^\dagger \hat U,\hat \rho\}$, where $\hat U$ is
a unitary operator that shifts the rotor's angular momentum \cite{Lindblad1976}. The
planar diffusion equation includes a channel with shifts of
$\pm2\hbar$ \cite{CubePapendell2017}. 

For the cubic rotor, the quartic term in the form factor gives the leading
decoherence rate $\Gamma_{\rm c}\sin^2(2\omega)
=\Gamma_{\rm c}[1-\cos(4\omega)]/2$. For the transfer and variance relations below, we treat the rotor as
planar, with a face normal held along the laboratory $z$ axis, and
retain only the elastic-scattering contribution to its dynamics.
The fourth angular harmonic then gives the scattering generator
\begin{equation}
 \partial_t \hat \rho=
 \frac{\Gamma_{\rm c}}4
 \left(\mathcal D[e^{4i \hat \phi}]+\mathcal D[e^{-4i \hat \phi}]\right)
 \hat \rho.
 \label{eq:cubeGenerator}
\end{equation}
In the orientation basis, Eq. \eqref{eq:cubeGenerator} gives
$\partial_t  \rho( \phi, \phi') =
-\Gamma_{\rm c}\sin^2(2\omega) \rho( \phi,\phi')$,
where $\omega=\phi-\phi'$. The operators $e^{\pm 4i\hat \phi}$
shift the rotor angular momentum by $\pm 4\hbar$, respectively,
each at rate $\Gamma_{\rm c}/4$. The two shifts therefore leave
$\langle \hat L_z\rangle$ unchanged and give
$\partial_t\Var( \hat L_z)=8\hbar^2\Gamma_{\rm c}$.
Writing $ \hat L_z|m\rangle=m\hbar|m\rangle$, each jump connects
$m$ to $m\pm4$ and thus preserves $m$ modulo 4. The dynamics
therefore remains within the initial quarter-turn symmetry sector
whenever the rotor is prepared in a single sector.

Let $m_{\gamma,\mathrm{in}}$ and $m_{\gamma,\mathrm{out}}$ denote the
photon angular-momentum projection quantum numbers along the face-normal
axis before and after scattering, respectively. Fourfold rotational symmetry about this axis
requires $m_{\gamma,\mathrm{out}}-m_{\gamma,\mathrm{in}}\in 4\mathbb{Z}$.
This selection rule holds at every wavelength. For fixed photon modes,
the scattering amplitude is periodic in the rotor angle $\phi$ with
period $\pi/2$ and therefore contains only harmonics $e^{4in\phi}$,
with $n\in\mathbb Z$. Because the bath is isotropic, the decoherence
rate is invariant under a common rotation of the two orientations at
fixed separation $\omega$. Averaging over this common angle removes
cross terms between distinct harmonics, leaving a nonnegative rate
for each transfer $4n\hbar$. Reflection in a symmetry plane of the
cube containing the rotation axis exchanges the two signs of the
transfer and leaves the unpolarized bath invariant. The opposite
transfers thus have equal rates.

Let $j=1,2,\ldots$ label the allowed transfer magnitudes $4j\hbar$,
and let $W_{{\rm c},j}$ denote the combined rate of the two jumps
$\pm4j\hbar$. The two signs occur at equal rates, so their contributions
linear in $\hat L_z$ cancel, while their quadratic contributions sum to
$(4j\hbar)^2 W_{{\rm c},j}$. Thus the mean angular momentum is unchanged,
and this pair contributes $(4j\hbar)^2 W_{{\rm c},j}$ to the variance
growth. For independent, recoil-free scattering events with a finite
second jump moment, the visibility-decay rate and the angular-momentum
variance growth are given by
\begin{align}
&\Lambda_{\rm c}(\omega;T)
 =\sum_{j\geq1}W_{{\rm c},j}[1-\cos(4j\omega)]\nonumber,\\
&\partial_t\Var(\hat L_z)
=16\hbar^2\sum_{j\geq1}j^2W_{{\rm c},j}.
\label{eq:cubeAllJumps}
\end{align}
For two narrow orientational wave packets held at a fixed angular
separation $\omega$ for a time $t$, the fringe visibility upon
recombination is \cite{Loudon2000}
\begin{equation}
\mathcal V(t;\omega)
  = \frac{I_{\max}-I_{\min}}{I_{\max}+I_{\min}},
\end{equation}
where $I_{\max}$ and $I_{\min}$ are the maximum and minimum signals
obtained by varying the relative phase. For elastic scattering at fixed
temperature $T$, Eq. \eqref{eq:master_equation} gives
$\mathcal V(t;\omega)/\mathcal V(0;\omega)
=\exp[-t\Lambda_{\rm c}(\omega;T)]$.
The elastic decoherence rate thus follows from the logarithmic slope
$\Lambda_{\rm c}(\omega;T)=-\partial_t\ln\mathcal V(t;\omega)$.

To see which angular-momentum transfers these visibility measurements
can resolve, we evaluate Eq. \eqref{eq:cubeAllJumps} at $\omega=\pi/8$ and $\omega=\pi/4$.
Subtracting the decay rate at $\pi/4$ from twice the rate at $\pi/8$
cancels all contributions except those from channels with
$j=2,6,10,\ldots$, giving
\begin{equation}
2\Lambda_{\rm c}(\pi/8;T)-\Lambda_{\rm c}(\pi/4;T)
= 4\sum_{r=0}^{\infty} W_{{\rm c},4r+2},
\label{eq:cubeTwoAngles}
\end{equation}
where $r=0,1,2,\ldots$ enumerates the channels $j=4r+2$.
In Eq. \eqref{eq:cubeTwoAngles}, only channels with
$j\equiv 2\pmod 4$ contribute. Since their rates are nonnegative,
a positive difference signals at least one transfer channel of
magnitude $8\hbar,24\hbar,40\hbar,\ldots$ . A zero difference rules
out all channels in this subset but leaves the other higher transfers
unconstrained. Combining the angular-momentum variance growth with
the visibility-decay rate at $\omega=\pi/4$ gives a test sensitive
to every channel with $j\geq 2$
\begin{equation}
\partial_t \Var(\hat L_z)
 \ \geq\ 8\hbar^2\Lambda_{\rm c}(\pi/4;T).
 \label{eq:cubeInequality}
\end{equation}
At $\omega=\pi/4$, each odd-$j$ channel contributes
$2W_{{\rm c},j}$ to the visibility-decay rate, while the even-$j$
channels give zero. Taking the difference between the two sides of
Eq. \eqref{eq:cubeInequality} cancels the $j=1$ term and leaves
a strictly positive coefficient for every $W_{{\rm c},j}$ with
$j\geq2$. Since the rates are nonnegative, equality holds precisely
when all channels with $j\geq2$ have zero rate. The leading
finite-size contribution saturates the bound because it produces
only $\pm4\hbar$ jumps.
Both tests follow from fourfold symmetry and the assumed elastic
scattering dynamics, so they remain valid beyond the long-wavelength
expansion of the first Born amplitude. To apply them experimentally,
the visibility-decay rates must be measured at fixed packet
separations, and the contributions of packet spreading and other
noise sources to the measured slopes must be accounted for.

To quantify the excess variance growth above the lower bound in
Eq. \eqref{eq:cubeInequality}, we define
\begin{equation}
\label{eq:excess}
E_{\rm c}=\frac{\partial_t \Var(\hat L_z)}{16\hbar^2}
-\frac{\Lambda_{\rm c}(\pi/4;T)}{2}.
\end{equation}
Substituting Eq. \eqref{eq:cubeAllJumps} into Eq. \eqref{eq:excess} gives
\begin{equation}
E_{\rm c}=\sum_{j\geq2}
(j^2-\mathbf{1}_{\{j\ {\rm odd}\}})W_{{\rm c},j}.
\end{equation}
The coefficient is $j^2$ for even $j$ and $j^2-1$ for odd $j$.
Its minimum over $j\geq2$ is four, attained at $j=2$.
Thus $E_{\rm c}/4$ bounds the total rate of higher transfers from
above, while Eq. \eqref{eq:cubeTwoAngles} gives a lower bound by
selecting the channels with $j\equiv2\pmod 4$. Together
\begin{align}
\frac{2\Lambda_{\rm c}(\pi/8)-\Lambda_{\rm c}(\pi/4)}{4}
&\leq \sum_{j\ge2} W_{{\rm c},j}
\leq \frac{E_{\rm c}}{4}.
\end{align}
Both bounds are attained simultaneously when all transfers larger
than $4\hbar$ have magnitude $8\hbar$. Thus an experimental upper
confidence limit on $E_{\rm c}$, divided by four, gives an upper
confidence limit on the total rate of higher transfers. This
inference assumes fourfold symmetry about a fixed face-normal axis
and requires the measured slopes to isolate the elastic scattering
contribution.
Combining the two visibility-decay rates with the variance growth
sharpens the upper bound on the total rate of higher transfers.

Let $S_{\rm c}=\sum_{j\geq2}W_{{\rm c},j}$ and define
$A_{\rm c}=[2\Lambda_{\rm c}(\pi/8;T)-\Lambda_{\rm c}(\pi/4;T)]/4$.
By Eq. \eqref{eq:cubeTwoAngles}, $A_{\rm c}$ is the total rate of
channels with $j\equiv2\pmod 4$. For these channels, the coefficient
of $W_{{\rm c},j}$ in $E_{\rm c}$ is at least four, with equality
at $j=2$. The remaining channels with $j\geq2$ have total rate
$S_{\rm c}-A_{\rm c}$ and coefficients of at least eight, with
equality at $j=3$. Thus
$E_{\rm c}\geq4A_{\rm c}+8(S_{\rm c}-A_{\rm c})$, which gives
\begin{equation}
 A_{\rm c}\ \le S_{\rm c}\ \le \frac{E_{\rm c}+4A_{\rm c}}{8}.
 \label{eq:joint}
\end{equation}
The upper bound in Eq. \eqref{eq:joint} is attained when the only
higher transfers have magnitudes $8\hbar$ and $12\hbar$, in any
proportion. The rate of the fundamental $\pm4\hbar$ jumps cancels
from both $A_{\rm c}$ and $E_{\rm c}$. For example, if all higher
transfers have magnitude $12\hbar$, then $A_{\rm c}=0$ and
$E_{\rm c}=8W_{{\rm c},3}$. The visibility measurement at $\pi/8$
then reduces the upper bound from $E_{\rm c}/4$ to $E_{\rm c}/8$,
which equals the actual rate of higher transfers. If instead
$E_{\rm c}=4A_{\rm c}$, the two bounds coincide and any higher
transfer must have magnitude $8\hbar$.

The two observables probe complementary features of the scattering.
Visibility at a fixed angular separation probes the phase acquired
under each jump, while angular-momentum variance weights each jump
by the square of its magnitude. To combine the measurements, the
packet separation must remain fixed during each visibility measurement,
and all slopes must refer to the same rotor and bath conditions.
Residual torque noise must also be characterized independently because
it contributes directly to the variance growth. Under these conditions,
a positive $E_{\rm c}$ reveals photon-induced transfers beyond the
leading $\pm4\hbar$ channel, and the two visibility angles bound their
combined rate without resolving individual jumps.

\section{Breaking fourfold symmetry with unequal transverse edges}
\label{sec:transverse}
For an ideal cube, the elastic decoherence rate vanishes at a
quarter-turn about a face normal. A small mismatch between the two
transverse edge lengths breaks this symmetry and allows scattered
photons to distinguish the two orientations. We derive the resulting
twofold contribution in the first Born approximation and show how
visibility-decay rates at $\pi/2$ and $\pi/4$ can separate it from
the leading fourfold contribution of the ideal cube.

We consider a homogeneous rectangular particle with edge lengths
$d_x$ and $d_y$ transverse to the rotation axis $z$, edge length
$d_z$ along that axis, volume $V=d_xd_yd_z$, and isotropic
dielectric contrast $\chi_{\rm c}$. To isolate the effect of a
transverse edge mismatch, we define $d=(d_x+d_y)/2$ and set
$d_z=d$, so that $d_x=d_y$ recovers the ideal cube. We characterize
the mismatch by $D_{xy}=d_x^2-d_y^2$ and its dimensionless form
$\delta=D_{xy}/d^2$. For $qd\ll1$, the normalized form factor
entering the first Born amplitude has the expansion
\begin{equation}
\label{eq:Fq}
F(\mathbf q)=1-\frac{1}{24}\sum_i d_i^2 q_i^2+O((qd)^4).
\end{equation}
Let $Q(\mathbf u)=u_x^2-u_y^2$, where $\mathbf u=\mathbf q/q$.
The part of the quadratic term in Eq. \eqref{eq:Fq} that changes under
rotation about $z$ is $-D_{xy}q^2Q(\mathbf u)/48$. For a rotation
$R_z(\omega)$, let $\Delta F^{(2)}$ denote the difference between
the quadratic form-factor terms for the two orientations. Averaging
over the direction $\mathbf u$ gives
$\langle Q^2\rangle_{\mathbf u}=4/15$ and
$\langle Q(\mathbf u)Q(R_z^T\mathbf u)\rangle_{\mathbf u}
=(4/15)\cos(2\omega)$. Hence
\begin{equation}
\label{eq:deltaf}
  \left\langle \left|\Delta F^{(2)}\right|^2
  \right\rangle_{\mathbf u}
  = \frac{D_{xy}^2 q^4}{2160}\sin^2\omega.
\end{equation}
Substituting into Eq. \eqref{eq:cubeIntegral}, with
$d_{\rm c}^6$ replaced by $V^2$, and using $q^2=2k^2(1-v)$ gives
the scattering-angle integral
\begin{equation}
\label{eq:scattering-angle}
  \int_{-1}^{1} \D v\,\frac{1+v^2}{2}\,[2(1-v)]^2
  = \frac{112}{15}.
\end{equation}
The factor $q^4$ in Eq. \eqref{eq:deltaf} supplies four additional powers of $k$,
giving the thermal integral
$\int_0^\infty \D k\,k^{10}n_B(k,T)=10!\,\zeta(11)k_T^{11}$.
Combining this result with Eq. \eqref{eq:scattering-angle} gives the leading twofold
decoherence rate $\Gamma_{\rm rec}\sin^2\omega$, with
\begin{equation}
\Gamma_{\rm rec}
  = \frac{784\,\zeta(11)}{\pi^3}\,
    c\chi_{\rm c}^2 V^2 D_{xy}^2 k_T^{11}.
  \label{eq:rec}
\end{equation}
Here the subscript $\mathrm{rec}$ denotes the rectangular particle,
and $\Gamma_{\rm rec}$ is the peak twofold rate due to the transverse
edge mismatch.
For unequal transverse edges, the orientation-dependent term in the
form factor is quadratic in $q$. Its squared modulus contributes
four additional powers of $k$ to the dipole spectral weight
$k^6 n_B(k,T)$, giving a rate proportional to $T^{11}$. For the
ideal cube, the quadratic term is rotationally invariant. The first
orientation-dependent term is quartic in $q$, giving the $T^{15}$
law at the same order in dielectric contrast.
\begin{figure}[!htbp]
\centering\includegraphics[width=1.02\linewidth]{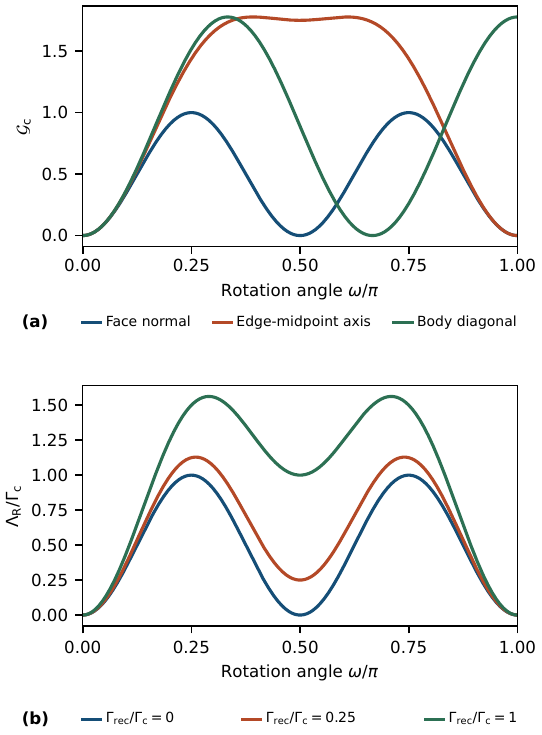}
\caption{Effect of rotation axis and transverse edge mismatch on
elastic rotational decoherence. (a) Angular factor $\mathcal G_{\rm c}$
for an ideal cube rotated about three axes through its center.
The face normal passes through the centers of two opposite faces,
the edge axis passes through the midpoints of two opposite parallel
edges, and the body diagonal joins two opposite vertices. The smallest
positive angles that restore the cube are $\pi/2$, $\pi$, and
$2\pi/3$, respectively, giving the first zero of each curve after
$\omega=0$. (b) Normalized first Born decoherence rate for rotation
about a face normal, shown for $\Gamma_{\rm rec}/\Gamma_{\rm c}=0$,
$0.25$, and $1$. At $\omega=\pi/2$, the fourfold contribution
vanishes, so the height of each curve equals
$\Gamma_{\rm rec}/\Gamma_{\rm c}$ to leading order.}
\label{fig:cubeangles}
\end{figure}

To determine when the edge mismatch becomes comparable to the
ideal-cube contribution, we consider the limit $x=dk_T\to0$ with
$\delta=O(x^2)$. For rotations about $z$, the quadratic
orientation-dependent term due to the mismatch has azimuthal
orders $\pm2$, while the quartic orientation-dependent term of
the ideal cube has orders $\pm4$. Their interference therefore
vanishes upon averaging over the azimuth of $\mathbf u$. In the first Born approximation, the leading contributions to the
orientational decoherence rate of the nearly cubic particle are
\begin{align}
\Lambda_{\rm R}(\omega;T)
&= \Gamma_{\rm rec}(T)\sin^2\omega
  + \Gamma_{\rm c}(T)\sin^2(2\omega)\nonumber\\
&+ O \left(c\chi_{\rm c}^2 d^{14}k_T^{15} x^2\right),
\end{align}
where $\Gamma_{\rm c}$ in Eq. \eqref{eq:cubeThermal} is evaluated
at $d_{\rm c}=d$. Equating the two peak rates gives
\begin{equation}
  |\delta|
  = \sqrt{\frac{36608\,\zeta(15)}{11025\,\zeta(11)}}\,
    x^2 +O(x^4)
  \simeq 1.822\,x^2.
\end{equation}
At $\omega=\pi/2$, the fourfold contribution vanishes, so the
quarter-turn rate gives $\Gamma_{\rm rec}$ to leading order.
At $\omega=\pi/4$, the fourfold contribution reaches its maximum
and the twofold contribution equals $\Gamma_{\rm rec}/2$. Thus
$\Lambda_R(\pi/4)-\Lambda_R(\pi/2)/2$ gives
$\Gamma_{\rm c}$ to the same order. Changing $d_z$ alone, with
$d_x=d_y$, preserves the fourfold symmetry about $z$ and leaves
the quarter-turn rate exactly zero.
This crossover describes the contribution of order $\chi_{\rm c}^2$.
At finite dielectric contrast, unequal transverse edges can also
produce a static polarizability difference $\alpha_x-\alpha_y$.
The resulting dipole contribution has the same $\sin^2\omega$
dependence and scales as $T^7$ for a frequency-independent
polarizability. 
A nonzero elastic quarter-turn rate about an aligned
face normal therefore reveals broken fourfold symmetry. Attributing
a measured signal to the $T^{11}$ contribution in Eq. \eqref{eq:rec}
requires accounting for the dipole contribution and other sources
of visibility loss.

Figure \ref{fig:cubeangles}(a) shows how the rotation axis determines
which orientations of an ideal cube can be distinguished by scattered
photons. For rotation about a face normal, the leading rate follows
$\sin^2(2\omega)$. It is largest at $\omega=\pi/4$ and $3\pi/4$,
halfway between orientations related by the fourfold symmetry, and
vanishes at $\pi/2$ and $\pi$. The other axes give distinct patterns.
A rotation about a body diagonal first restores the cube at $2\pi/3$,
where the rate returns to zero before rising again. For rotation about
an edge-midpoint axis, the curve remains near its maximum over a broad
range around $\pi/2$ and first returns to zero at $\pi$. Thus the same
quarter-turn that preserves coherence about a face normal can produce
substantial visibility loss about either of the other axes.

Figure \ref{fig:cubeangles}(b) shows how this pattern changes when
the axis is held along the face normal and the two transverse edge
lengths become unequal. A quarter-turn now exchanges the long and
short edges, allowing scattered photons to distinguish the two
orientations. The zero at $\omega=\pi/2$ becomes a finite minimum
whose normalized height is $\Gamma_{\rm rec}/\Gamma_{\rm c}$ to
leading order. The additional twofold contribution is strongest at
$\pi/2$, so it also shifts the two neighboring peaks toward the
central minimum. At $\omega=\pi$, all three curves still vanish
because a half-turn restores the rectangular particle. The finite
quarter-turn signal together with the persistent half-turn zero
therefore reveals the reduction from fourfold to twofold symmetry,
provided the rotation axis is aligned with the face normal.

\begin{figure}[!htbp]
\centering\includegraphics[width=1.01\linewidth]{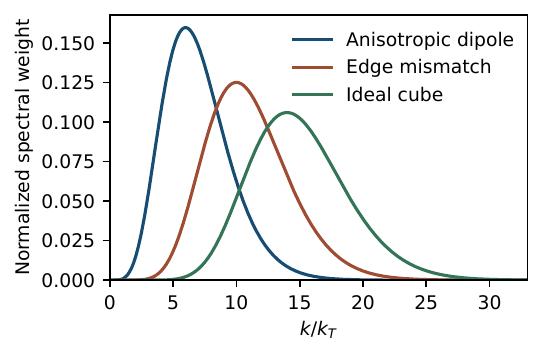}
\caption{Normalized spectral weights for orientational decoherence due
to elastic scattering of blackbody photons. Here $k_T=k_B T/(\hbar c)$
is the thermal wavenumber at bath temperature $T$. With $y=k/k_T$,
each curve is $y^n/[(e^y-1)n!\,\zeta(n+1)]$ and has unit area in $y$.
For an anisotropic electric dipole (blue, $n=6$), the photon density
contributes a factor $k^2$ and the squared scattering-amplitude
difference contributes $k^4$. In the first Born approximation, the
leading orientation-dependent form-factor term is quadratic in the
wave-vector transfer for unequal transverse edges (orange, $n=10$)
and quartic for an ideal cube (green, $n=14$). At fixed scattering
angle, squaring these terms supplies the additional factors $k^4$
and $k^8$, respectively.}
\label{fig:spectra}
\end{figure}

Figure \ref{fig:spectra} shows which photon wavenumbers contribute
most strongly to orientational decoherence in each of the three cases.
The area under each normalized curve between $y_1$ and $y_2$ gives
the fraction of the corresponding decoherence rate contributed by
photons with $y_1\leq k/k_T\leq y_2$. All three curves describe the same photon bath. For an
anisotropic dipole, the spectral weight peaks near $k=6k_T$. For
unequal transverse edges, the orientation-dependent form factor is
quadratic in the wave-vector transfer $q$, so its squared modulus
supplies four additional powers of $k$ at fixed scattering angle.
This suppresses the relative contribution of long-wavelength photons
and shifts the peak to $k\simeq10k_T$. For the ideal cube, the
quadratic term is independent of orientation. The first
orientation-dependent term is quartic in $q$, shifting the peak
further to $k\simeq14k_T$. At still higher wavenumbers, the
exponential decrease in blackbody occupation causes all three curves
to fall.
The lower peak of the ideal-cube curve reflects the spread of its
normalized weight over a broader wavenumber interval. Absolute rates
must be obtained from the corresponding unnormalized spectra. In
particular, the ideal-cube rate is especially sensitive to the
shorter-wavelength part of the thermal distribution, so the condition
$kd_{\rm c}\ll1$ must hold throughout the band contributing to that
rate. This motivates the comparison with the full cube form factor
in the following section.

\section{Numerical validation of the cube decoherence rate}
\label{sec:cube_numerical_range}
For an ideal dielectric cube, a relative rotation of $\pi/4$ about
a face normal maximizes the leading fourfold decoherence rate. At
this angle and a fixed bath temperature, we test the two approximations
that determine the predicted rate. First, we assess the long-wavelength
expansion in $k d_{\rm c}$ by comparing the analytical rate with a
numerical integration of the full first Born form factor in Eq. \eqref{eq:cubeBorn}.
We then compare the full first Born rate with a coupled-dipole
calculation to determine how the internal electric field modifies
the rate at finite dielectric contrast. Throughout this section,
$x=d_{\rm c}k_T$, and $\chi_{\rm c}$ is real and independent of
frequency.

\subsection{Accuracy of the long-wavelength expansion}
For a relative rotation of $\pi/4$ about a face normal, the leading
long-wavelength rate is $\Gamma_{\rm c}(T)$. Its accuracy depends on
how well the quartic term in the cube form factor describes the
orientation dependence over the thermally populated photon spectrum.
As Figure \ref{fig:spectra} shows, the leading cubic-rotor rate weights photons near
$k=14k_T$ most strongly. These photons probe a size parameter
$k d_{\rm c}$ appreciably larger than $x=d_{\rm c}k_T$. We quantify
the resulting correction by comparing $\Gamma_{\rm c}(T)$ with
$\Lambda_{\rm c}^{\rm B}(\pi/4;T)$, obtained by retaining the full
product of sinc functions in Eq. \eqref{eq:cubeBorn}.

The first correction arises from interference between the quartic
and sixth-order terms in the form-factor difference. Let
$R=R_z(\pi/4)$, define $H_6(\mathbf u)=\sum_{i=x,y,z}u_i^6$, and
write $\Delta H=H(\mathbf u)-H(R^{T}\mathbf u)$ for either
$H=H_{\rm c}$ or $H=H_6$. Expanding the form factor in Eq. \eqref{eq:cubeBorn}
two orders beyond the leading orientation-dependent term gives
\begin{equation}
\begin{aligned}
  \Delta F_{\rm c}
  ={}&-\frac{(q d_{\rm c})^4}{2880}\,\Delta H_{\rm c} \\
     &+(q d_{\rm c})^6
       \left(
         \frac{\Delta H_{\rm c}}{69120}
         -\frac{\Delta H_6}{181440}
       \right)
       +O\left((q d_{\rm c})^8\right).
\end{aligned}
\end{equation}
The leading squared difference is of order $(q d_{\rm c})^8$,
while the interference term is of order $(q d_{\rm c})^{10}$.
Since $\Delta H_{\rm c}$ has spherical-harmonic degree four, only
the degree-four component of $\Delta H_6$ contributes to their
angular overlap. The isotropic average gives
$\langle\Delta H_{\rm c}\Delta H_6\rangle_{\mathbf u}
=(15/11)\langle(\Delta H_{\rm c})^2\rangle_{\mathbf u}$.
Using $q^2=2k^2(1-v)$ in Eq. \eqref{eq:cubeIntegral}, the two additional powers of
$q$ change the thermal moment from $k^{14}n_{\rm B}(k,T)$ to
$k^{16}n_{\rm B}(k,T)$. Performing the scattering-angle and
thermal integrals yields
\begin{equation}
  \frac{\Lambda_{\rm c}^{\rm B}(\pi/4;T)}{\Gamma_{\rm c}(T)}
  = 1-\frac{925\,\zeta(17)}{28\,\zeta(15)}\,x^2+O(x^4).
\end{equation}
The negative correction shows that the quartic approximation
overestimates the elastic decoherence rate at small $x$. Its
coefficient is approximately $33.03$, reflecting the sensitivity
of the rate to photons on the high-wavenumber side of the thermal
spectrum.

To determine the accuracy range directly, we evaluate Eq. \eqref{eq:cubeIntegral}
using the full form factor in Eq. \eqref{eq:cubeBorn}. At $x=0.025$, the resulting
rate is $0.980\,\Gamma_{\rm c}$. The fractional deficit
$1-\Lambda_{\rm c}^{\rm B}(\pi/4;T)/\Gamma_{\rm c}(T)$ reaches
$5\%$ at $x=0.03953$ and $10\%$ at $x=0.05683$. Thus, for this
orientation, $d_{\rm c}k_T\lesssim0.04$ gives a practical criterion
for keeping the finite-size correction to about $5\%$ or less.
These thresholds quantify the error from truncating the form factor
within the first Born approximation. The effect of finite dielectric
contrast is examined separately below.

\subsection{Finite dielectric contrast}
The first Born approximation evaluates the polarization induced in
the cube using the incident electric field. At finite dielectric
contrast, the induced polarization also produces an electric field
inside the particle. To include this contribution, we use the
discrete-dipole approximation (DDA), following the approach to cube
scattering studied in \cite{Yurkin2013,DraineFlatau1994}. We divide the cube
into $N^3$ cells of edge length $a=d_{\rm c}/N$ and represent each
cell by an electric dipole at its center. The dipole moment of cell
$i$ is $\mathbf p_i=\epsilon_0\alpha_{\rm cell}\mathbf E_{{\rm loc},i}$,
where $\mathbf E_{{\rm loc},i}$ is the sum of the incident field and
the fields radiated by all other dipoles. The cell polarizability,
expressed in units of volume, is
\begin{equation}
\alpha_{\rm cell}^{-1}
= \frac{1+\chi_{\rm c}/3}{a^3\chi_{\rm c}}
-\frac{ik^3}{6\pi}.
\end{equation}
The first term is the inverse static Clausius--Mossotti
polarizability of a cell \cite{DraineFlatau1994}. The imaginary term accounts for radiation
by the dipole and is present even for the real dielectric contrast
considered here. At each photon wavenumber $k$, the outgoing vacuum
dyadic Green tensor gives the field at one cell due to a dipole at
another. Solving the resulting coupled equations determines all
dipole moments self-consistently.

We then sum the fields radiated by the dipoles to obtain the complex
far-field scattering amplitude for each of the two cube orientations,
separated by $\pi/4$ about a face normal. For each incident and
outgoing photon mode, we use the same propagation directions and
polarization vectors in the laboratory frame for both orientations. By the decoherence kernel in Eq. \eqref{expr5}, the contribution of a given incident
and outgoing photon-mode pair to the decoherence rate is proportional
to $|f_0-f_{\pi/4}|^2$, where both amplitudes are evaluated for the
same laboratory-frame directions and polarizations. Taking the difference before squaring retains
the relative phase of the amplitudes: even when the two orientations
give the same scattered intensity in a mode, a phase difference can
allow that mode to carry orientational information. Averaging over
photon directions and polarizations and integrating over the
blackbody spectrum gives $\Lambda_{\rm c}^{\rm DDA}(\pi/4,T,N)$.

To quantify the effect of the internal field, we compare this rate
with the continuum first Born result at the same cube size,
dielectric contrast, and bath temperature:
\begin{equation}
    \mathcal R_N(x,\chi_{\rm c})=\frac{\Lambda_{\rm c}^{\rm DDA}(\pi/4,T,N)}{\Lambda_{\rm c}^{\rm B}(\pi/4,T)} \qquad x=d_{\rm c}k_T.
\end{equation}
The denominator uses the full sinc form factor in Eq. \eqref{eq:cubeBorn} and
therefore retains the complete wavelength dependence of the first
Born amplitude. Once convergence with grid refinement has been
checked, $\mathcal R_N>1$ indicates that the internal field enhances
the decoherence rate, while $\mathcal R_N<1$ indicates suppression.
\begin{figure}[tb]
 \centering
\includegraphics[width=0.98\linewidth]{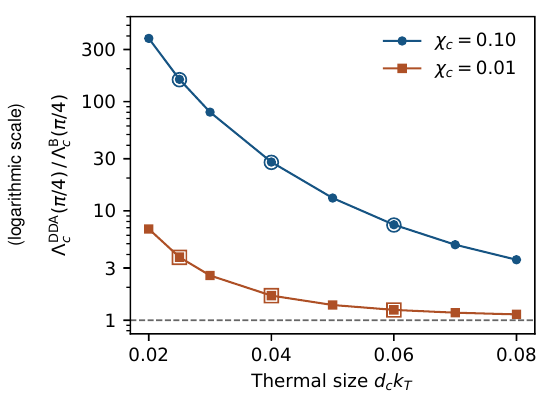}
\caption{Effect of finite dielectric contrast on the elastic
decoherence rate of a cube for a relative rotation of $\pi/4$ about
a face normal. The ratio $\mathcal R_N$ compares the coupled-dipole
rate with the full first Born rate at the same thermal size
$x=d_{\rm c}k_T$ and dielectric contrast $\chi_{\rm c}$. The dashed
line at unity marks agreement between the two rates. Filled symbols
show results for $N=8$ cells per edge, and open symbols show the
$N=10$ results at three selected sizes.}
 \label{fig:cube_finite_contrast}
\end{figure}
Figure \ref{fig:cube_finite_contrast} shows that internal-field
effects enhance the elastic decoherence rate relative to the
full first Born prediction. This enhancement becomes more
pronounced with increasing dielectric contrast and decreasing
thermal size. At small thermal sizes, the first Born scattering
amplitude is dominated by orientation-independent contributions,
which cancel when the amplitudes of the two orientations are
subtracted. The remaining orientation-dependent contribution
is therefore particularly sensitive to internal-field corrections.
As the thermal size increases, the finite-wavelength contribution
to the first Born amplitude becomes more significant, reducing
the relative enhancement associated with the internal field.
For weaker dielectric contrast, the coupled-dipole results
approach the first Born prediction more closely, consistent
with the perturbative nature of the latter. The persistence
of these trends under spatial grid refinement supports their
physical origin rather than a numerical discretization artifact.
Further numerical convergence tests and consistency checks
against cubic symmetry, the weak-contrast limit, and an example of the absolute
decoherence rate at room temperature are presented
in Appendix \ref{app:ddaChecks}.

\section{Conclusion}
\label{sec:conclusion}
We have shown how elastic scattering of blackbody photons can resolve
the orientation of a homogeneous dielectric cube even though its
electric-dipole polarizability is isotropic. For rotations about a face
normal, two angles illustrate the distinction between dipole isotropy
and the symmetry of the full scattering amplitude. A quarter-turn
restores the cube, so the elastic decoherence rate vanishes exactly at
every wavelength. A rotation by $\pi/4$ leaves the dipole response
unchanged but reorients the edges. In the first Born approximation,
the first term in the cube form factor that distinguishes these
orientations is quartic in the wave-vector transfer. Its thermal
average gives the leading rate proportional to
$\chi_{\rm c}^{2}d_{\rm c}^{14}T^{15}$. We obtained both its absolute
prefactor and its angular dependence for an arbitrary relative rotation
$R$. The angular factor $\mathcal G_{\rm c}(R)$ vanishes precisely for
the 24 proper rotations that restore the cube.

For rotation about a face normal, fourfold symmetry also connects
visibility decay to the angular momentum carried by the scattered
photons. At every wavelength, the allowed transfers to the rotor are
integer multiples of $4\hbar$, while the leading long-wavelength term in the first Born approximation produces only the jumps $\pm4\hbar$. We showed that the
growth rate of $\Var(\hat L_z)$ and the visibility-decay
rate at $\pi/4$ together place an upper bound on the combined rate of
larger jumps. A second visibility measurement at $\pi/8$ isolates a
subset of these transfers and sharpens the bound. These relations
provide a way to test whether the fundamental jumps account for the
observed angular-momentum diffusion without resolving individual
scattering events. A small mismatch between the transverse edges
provides a distinct signature. At leading order in dielectric
contrast, it opens a twofold channel proportional to $T^{11}$ whose
strength can be extracted from visibility decay at $\pi/2$, where the
ideal-cube contribution vanishes exactly.

At finite dielectric contrast $\chi_{\rm c}$, the field produced by the induced
polarization inside the cube can substantially enhance orientational
decoherence, even when the long-wavelength expansion accurately
reproduces the full first Born rate. This sensitivity arises because
the orientation-independent terms cancel in the difference between
the scattering amplitudes, leaving a weak signal that internal fields
can appreciably modify. The asymptotic temperature dependence of the
rate at fixed dielectric contrast therefore remains open. Identifying
the leading orientation-dependent contribution from internal fields
would establish how the rate scales as the bath temperature is lowered.

Experimentally, a central challenge is to distinguish the decoherence
caused by elastic scattering from imperfections and other sources of
angular-momentum diffusion. For a well-aligned rotation axis, a finite
quarter-turn rate signals broken fourfold symmetry. Attributing that
signal to the predicted $T^{11}$ channel also requires characterizing
the static polarizability anisotropy, which can produce a $T^7$
contribution with the same angular dependence. Measurements at several
bath temperatures and fixed angular separations, together with an
independent estimate of residual torque noise, could separate these
contributions in a single rotor. Developing such a protocol is a 
next step toward testing symmetry-controlled rotational decoherence and
placing quantitative bounds on higher angular-momentum-transfer
channels.

\subparagraph{Acknowledgments.} 
HN acknowledges support from the PhoQuant project, funded by the Bundesministerium für
Forschung, Technologie und Raumfahrt (BMFTR).

\subparagraph{Data availability.}
The data supporting the findings of this study are available from the corresponding author upon reasonable request.

\appendix
\section{Numerical convergence}
\label{app:ddaChecks}
We tested the numerical accuracy of the rates in Figure \ref{fig:cube_finite_contrast} by refining
both the integration rules and the spatial grid. For each incident and outgoing photon direction, we used 6
Gauss-Legendre nodes in the polar cosine and 16 equally spaced
azimuthal points. The thermal integral used 12 generalized
Gauss-Laguerre nodes with weight $y^{10}e^{-y}$, where $y=k/k_T$.
Thus, the quadrature settings were initially
$(6,16,12)$, denoting the numbers of polar-cosine nodes, azimuthal
points, and thermal nodes, respectively. At fixed $N=6$ and
$\chi_{\rm c}=0.10$, increasing these settings to $(10,32,18)$ changed
$\mathcal R_6$ by less than $2\times10^{-6}$ in relative terms at both
$x=0.025$ and $0.060$.
Refining the spatial grid from $N=8$ to
$N=10$ cells per edge changed $\mathcal R_N$ by less than $1\%$ at
the three sizes checked for both contrasts. At $x=0.025$ and
$\chi_{\rm c}=0.10$, further refinement from $N=10$ to $N=12$
changed the ratio from $158.94$ to $157.81$. The large enhancement
therefore persists under grid refinement, although a precision
estimate of the rate would require a continuum extrapolation.

We also checked the calculation against cubic symmetry and the
weak-contrast limit. At $\omega=\pi/2$, where symmetry requires
the elastic decoherence rate to vanish, the computed rate was below
$10^{-18}$ times the first Born rate at $\omega=\pi/4$ on the grids
used in Figure \ref{fig:cube_finite_contrast}.  Reducing the contrast to $\chi_{\rm c}=10^{-7}$
recovered the continuum first Born rate to within $0.4\%$ at both
$x=0.025$ and $0.060$ on the $N=8$ grid. 

To give an absolute rate for one point in
Figure~\ref{fig:cube_finite_contrast}, consider a bath at
$T=300\,\mathrm{K}$ and a cube with frequency-independent dielectric
contrast $\chi_{\rm c}=0.10$. The thermal size $x=d_{\rm c}k_T=0.025$
then corresponds to an edge length $d_{\rm c}\simeq191\,\mathrm{nm}$.
At $\omega=\pi/4$, the full first Born rate is approximately
$0.980\,\Gamma_{\rm c}$, or $1.20\times10^{-9}\,\mathrm{s}^{-1}$.
The coupled-dipole calculation with $N=10$ cells per edge gives an
enhancement factor of $\mathcal{R}_{10}=158.94$ and a decoherence rate of
$1.91\times10^{-7}\,\mathrm{s}^{-1}$. At this fixed angular separation,
elastic scattering alone would reduce the visibility to $1/e$ of its
initial value in approximately $61$ days. Together, these checks support the numerical consistency of the reported
rates within the tested grid resolutions.

\bibliography{ref}
\end{document}